\documentclass[acmsmall,screen,nonacm,natbib=false]{acmart}
\usepackage{document}

\title{Higher-Order Pattern Unification Using Scope Graphs}

\author{Tudor Andrei}
\orcid{0009-0007-4258-0831}
\affiliation{%
  \institution{Delft University of Technology}
  \city{Delft}
  \country{The Netherlands}
}
\author{Jesper Cockx}
\orcid{0000-0003-3862-4073}
\affiliation{%
  \institution{Delft University of Technology}
  \city{Delft}
  \country{The Netherlands}
}
\begin{document}

\begin{abstract}
Scope graphs provide an explicit representation of name binding and name
resolution that accounts for both lexical and non-lexical scoping, such as
modules, imports, qualified references, and forward references. Dependently
typed languages add a further challenge as inferring implicit arguments can
require higher-order unification, where a solution may depend on variables
introduced by surrounding binders.

This paper investigates how higher-order pattern unification can be combined
with scope-graph-based name binding in Statix, the constraint language of the
Spoofax language workbench, whose solver provides only first-order
unification. We implement a small dependently typed language whose type
checker uses scope graph information to determine which bound variables may
occur in a solution and to construct well-scoped higher-order solutions. The
implementation covers the pattern cases considered here, but not dynamic
pattern unification, since constraints cannot be postponed.

We also implement the core of the language in Elpi using Higher-Order Abstract
Syntax, where lexical binding and higher-order unification are provided by the
meta-language. The comparison shows that HOAS is convenient for lexical binders
and higher-order inference, while scope graphs directly represent more general
name resolution relations. This suggests that native support for higher-order
unification could improve scope-graph-based language implementations without
replacing their explicit representation of binding.

\end{abstract}

\maketitle


\section{\label{sec:introduction}Introduction}
Expressive type systems let programmers state invariants in the types of their programs, so that errors are reported at compile time instead of at run time.
Dependent type systems represent a significant step in this direction. They extend conventional type systems by allowing types to depend on values. This added expressiveness enables the encoding of precise specifications. This includes, for instance, types that capture the exact length of a list or enforce domain-specific constraints. As shown by the Curry-Howard correspondence \autocite{reis_curry-howard_nodate}, such type systems can express logical proofs. Writing a well-typed program becomes equivalent to constructing a proof of a logical proposition. As a result, languages with dependent types can function as proof assistants for higher-order intuitionistic logic. Implementations of these ideas can be seen in systems such as Lean, Agda, and Idris~2, where programming and formal verification are tightly integrated. The dependent type calculus introduces $\Pi$-types of the form $(x:A) \rightarrow B$, where $x$ can appear in the definition of $B$, apart from the regular function type $A \rightarrow B$. The variable $x$ is only known when we apply the function to an argument. The actual value of the argument will then be substituted for $x$ in $B$, to obtain the return type. 

For a dependently typed language to be considered practical, it needs to perform as much type inference as possible to avoid requiring
programmers to provide information that can be reconstructed from context.
Consider the function that adds an element to the head of a length-indexed
vector:
\[
    \mathit{cons} :
    (A : \mathit{Set}) \rightarrow
    (n : \mathit{Nat}) \rightarrow
    A \rightarrow
    \mathit{Vec}\ A\ n \rightarrow
    \mathit{Vec}\ A\ (\mathit{suc}\ n).
\]

The arguments $A$ and $n$ describe the element type and length of the input
vector. Requiring both arguments at every application would be cumbersome, so
dependently typed languages commonly allow them to be omitted when they can be
recovered from the remaining arguments. Recovering such arguments requires the type checker to compare dependent
types. For example, if the final argument has type $\mathit{Vec}\ A\ n$, then
the omitted length argument must be chosen so that the expected input type of
$\mathit{cons}$ agrees with that type. In general, the inferred term may depend on variables introduced by surrounding binders. Solving an equality between types can require inferring not only a term, but a function of the variables currently in scope, which is more complex than first-order unification and motivates the use of higher-order unification \autocite{mazzoli2016typechecking,miller_logic_1991}.

Binding introduced by dependent function types is, however, only one aspect of
name binding in a programming language. Name resolution may also depend on
modules, imports, inheritance, qualified names, and forward references. These
visibility relations do not necessarily follow the lexical nesting of the
abstract syntax tree
\autocite{4bf44aa1779c4a968c555e1b54e16119,neron_extensible_2015}. A language
implementation for dependent types has to support both the binding
structure that arises inside terms and types and the broader name-resolution
mechanisms of the surrounding programming language.

Language workbenches \autocite{erdweg_evaluating_2015} reduce the cost of implementing such a language. They provide reusable, declaratively specified infrastructure for parsing, name binding, type checking, and editor support. This is interesting for dependently typed languages, whose type checkers combine higher-order unification, weak head normalisation, and careful handling of binding and scope, all of which are cumbersome to build from scratch.

Spoofax \cite{6898704} is a language workbench developed at TU Delft.
Static semantics in Spoofax can be specified using Statix \cite{van_antwerpen_scopes_2018},
a constraint-based language for expressing typing and name-resolution rules.
Statix represents name binding explicitly through scope graphs. Scope graphs
model scopes as nodes and visibility relations as labelled edges, allowing
lexical and non-lexical name-resolution mechanisms to be expressed within the
same framework \cite{van_antwerpen_scopes_2018}. This makes them particularly suitable for
features such as imports, qualified references, and forward references.

However, the term language and built-in unification mechanism of Statix are
first-order. Binding structure is represented externally through the scope
graph rather than through binders in the meta-language. As a result,
operations needed by dependent type checking, such as substitution under
binders and higher-order unification of metavariables, cannot simply be
delegated to the host language and must instead be expressed explicitly.

A different approach is Higher-Order Abstract Syntax (HOAS)
\cite{pfenning_higher-order_nodate}, where object language binders are represented using
binders of the meta-language. In higher-order logic programming systems, this
representation provides direct support for operations such as capture-avoiding
substitution and higher-order unification. The trade-off is that such binding
mechanisms are fundamentally lexical, whereas scope graphs are designed to
represent more general visibility relations between scopes.

This trade-off motivates the central question of this work: can higher-order pattern unification be integrated with a scope-graph-based constraint system (RQ1)? Furthermore, how does such an approach compare to higher-order logic programming systems when implementing a dependently typed language (RQ2)?

To address these questions, we design and implement a higher-order pattern unification algorithm inside a scope-graph framework, and analyse its implications for implementing dependently typed languages in Spoofax.

\subsection{\label{sec:contributions}Contributions}

This paper addresses two research questions and makes the following contributions.

\paragraph{Higher-order pattern unification in scope-graph systems.}
We implement and study an algorithm for higher-order pattern unification in a constraint-based system that uses scope graphs for name binding. To validate the algorithm, we implement a minimal dependently typed core language in Statix (\cref{sec:Language,sec:Inference}), demonstrating that higher-order pattern unification can be integrated with scope-graph-based name resolution and supports core dependent type features.

\paragraph{Comparison of implementation paradigms for dependent typing.}
We provide a structured comparison between higher-order logic programming systems such as $\lambda$Prolog and scope-graph-based constraint systems in \cref{sec:ScopeGraphs}. The analysis qualitatively compares implementation trade-offs, including the treatment of binding, fresh name generation, modularity, and non-lexical scoping.
\section{\label{sec:statix}Background}

This section introduces dependent types and the name-binding requirements they
impose. We also present the two approaches to name binding compared in this paper:
scope graphs and higher-order abstract syntax.

\subsection{Dependent Types}
In most conventional type systems, the set of invariants a compiler can check is
fixed by its implementation. Dependent type systems, as introduced by
Martin-L{\"o}f \autocite{martinlof1984intuitionistic}, let types depend on
values, so programmers can express and verify their own invariants within the
type system. Binding values in types in turn requires type-level computation
(reduction). We use Agda \autocite{norell2007practical} for examples.

In the simply typed lambda calculus, a function type $A \to B$ describes functions that
take an argument of type $A$ and return a result of type $B$. The return type
$B$ is fixed and cannot refer to the value of the argument. A \emph{dependent
  function type} (or \emph{Pi type}), written $(x : A) \rightarrow B \ x$, generalises this by letting the return type $B \ x$ mention the argument $x$. When the return type does not depend on the argument, the Pi type reduces to an ordinary function type $A \to B$. As a first example, consider a function \texttt{zeros} : $\,(x : \mathsf{Int}) \rightarrow \, \mathsf{Vec} \  \mathsf{Int} \ x$, which produces a vector of zeros with length $x$. This cannot be expressed at the type level with an ordinary function type in the simply typed lambda calculus. 

In practice, many type arguments can be inferred from context. Most dependently typed languages allow such arguments to be marked as \emph{implicit}, meaning they are automatically filled in by the type checker. The canonical example is the identity function, which can be given the type $\text{id} : \{A : \text{Set}\} \to A \to A$, where the braces indicate that $A$ is implicit. The caller writes $\text{id}\; 42$ rather than
$\text{id}\; \mathbb{N}\; 42$, and the type checker infers that $A = \mathbb{N}$. This ability to infer implicit arguments is in fact a central motivation for this work. 

\subsection{Name binding}
Static analysis typically infers information about a name where it is
\emph{declared} and reuses it at its \emph{references}. Mapping each reference
to its declaration is called \emph{name resolution}
\autocite{4bf44aa1779c4a968c555e1b54e16119}. The rules for name resolution are
set by the language's scoping discipline. Under \emph{lexical scoping}, the most
common one \autocite{scott_programming_2015}, resolution proceeds outward
through the enclosing scopes of the AST and inner declarations shadow outer
ones. Many practical languages also have \emph{non-lexical} scoping that the AST
hierarchy cannot explain, such as module imports, class inheritance, qualified
names, and forward references. A type checker can then no longer simply follow
the AST. To check forward references, for instance, it must collect all
declarations of a scope before checking their uses. In most languages such
scoping is handled in an ad-hoc manner inside the type checker
\autocite{neron_extensible_2015}.

\subsection{Name binding in dependent types}

A dependently typed language adds subtle complexities to the name binding and resolution process. One difference from a simply typed language is the ability to bind variables (of any type) in types. When defining a function $f$ with argument $x$, the variable $x$ is bound both in the body of $f$ and in its return type. Another challenge of name binding comes with inference. In dependently typed languages inference is complex and requires higher-order unification \autocite{mazzoli2016typechecking,demoura2015elaboration,abel_extensions_2018}. This complexity arises from the presence of binders at the type level. In particular, when unifying two types, the solution can depend on these binders and will generally have the form of a function. More details about this process and how it is integrated into type checking are given in \cref{sec:hou}. 

Inference is commonly implemented by inserting \emph{metavariables} where a term
must be inferred. Unlike ordinary bound variables, metavariables start out
unsolved. Later, unification constraints generated during elaboration progressively
assign them solutions until the missing information is reconstructed
\autocite{gundry2010typeinference,dunfield2013complete}. In contrast to
Hindley-Milner inference \autocite{milner1978theory,damas1982principal}, where
first-order unification suffices, these solutions may depend on binders.
Because a metavariable may be solved in a different scope from the one in
which it was created, metavariables also pose a scoping problem of their own,
which we return to in \cref{sec:scopingmetas}.

\subsection{Scope Graphs}

Modern programming languages combine multiple scoping mechanisms, including lexical scoping induced by syntactic structure and non-lexical scoping arising from constructs such as imports, inheritance, or other visibility relations. Traditional formulations of name resolution, for instance based on hierarchical symbol tables, are well-suited for purely lexical scoping but become increasingly ad hoc when extended to accommodate such non-lexical mechanisms. Scope graphs provide a uniform representation in which both forms of scoping are modelled within a single formalism, by representing scopes as nodes in a graph and scoping relations as labelled edges.

Formally, a scope graph is a directed labelled graph $G = (S, E, D)$, where $S$ is a set of scopes, $D$ is a set of declarations, and $E \subseteq S \times L \times S$ is a set of labelled edges between scopes, for some set of labels $L$. Each declaration $d \in D$ is associated with a scope in $S$ and introduces a name. References to names occur in scopes and must be resolved to declarations. Lexical scoping is typically represented by edges corresponding to syntactic nesting, whereas non-lexical scoping mechanisms, such as imports or inheritance, are represented in the same graph as additional labelled edges \autocite{van_antwerpen_scopes_2018}. This representation abstracts from the concrete language constructs and instead captures name binding in terms of reachability in the graph.

Name resolution is defined as a path search problem over the scope graph. Given a reference to a name $x$ in a scope $s \in S$, resolution is equivalent to finding a declaration $d$ of $x$ in some scope $s'$ such that there exists a path from $s$ to $s'$ that satisfies a given resolution policy. Such a policy constrains the admissible sequences of edge labels and typically induces a preference ordering over paths in order to model shadowing. In particular, declarations that are reachable via preferred paths (for example, shorter paths or paths following specific edge labels) take precedence over others, ensuring that more local declarations shadow those that are more distant in the graph.

\subsection{Statix}

The ideas brought by scope graphs have been implemented in Statix, which is a constraint-based language used in the Spoofax language workbench for
specifying type systems and name resolution declaratively. Rather than constructing the scope graph procedurally, one specifies constraints that introduce scopes, declarations, and edges, as well as constraints that require certain references to resolve to declarations. Concretely, scope construction is expressed using constraints that generate fresh scopes, introduce declarations of names in scopes, and relate scopes via labelled edges. Name resolution is expressed by constraints of the form $\texttt{resolve}(s, x) = d$, requiring that the reference to $x$ in scope $s$ resolves to declaration $d$ according to the resolution policy induced by the scope graph.

The principal design choice in Statix is that terms are first-order: they are constructed from user-defined constructors and variables, but do not include higher-order constructs such as lambda abstractions. As a result, binding structure is not represented within terms themselves, but externally via scope graphs. Likewise, unification in Statix is restricted to first-order terms.
This separation enables flexible modelling of complex scoping mechanisms, including non-lexical scoping. 

An advantage of Statix is that scope graph constraints interact with other
semantic constraints, such as typing constraints: resolving a reference yields a
declaration whose type may be subject to further constraints, so name
resolution is part of a single constraint system rather than a separate phase.
Resolution constraints are solved only once the relevant part of the scope graph
is closed, that is, once Statix knows that the scope will not be extended.
Otherwise, they are suspended until more scopes, edges, and declarations are
added. This is what allows a type checker to handle forward references since a
reference can be required to resolve before its declaration has been created.

\subsection{Higher-Order Abstract Syntax}

An alternative approach to modelling name binding is given by Higher-Order
Abstract Syntax (HOAS), in which binding constructs of an object language are
represented using the binding mechanisms of a meta-language. A bound variable is
represented by a meta-level variable, so substitution and $\alpha$-equivalence
are handled implicitly by the meta-language. For example, a
$\lambda$-abstraction is represented as a meta-level function wrapped in a
\texttt{Lam} constructor:
\begin{align*}
[\![\lambda x.\ body]\!] \Rightarrow \mathsf{Lam}(\mathsf{fun}\ x \Rightarrow body)
\end{align*}

In functional meta-languages such as Agda or Coq, HOAS is hampered by the
intensional function space, which does not allow functions to be inspected, and
by strict positivity, which rejects constructors such as
\texttt{Lam : (Term $\rightarrow$ Term) $\rightarrow$ Term}. Parametric HOAS
\autocite{PHOAS} mitigates these problems at the cost of a more indirect
representation. Logic programming languages are a more natural fit.
$\lambda$Prolog and its descendants use $\lambda$-tree syntax
\autocite{lambda-tree}, in which programs define and quantify over lambda terms
and the runtime manages fresh variables as eigenvariables. In our work we use Elpi
\autocite{dunchev_elpi_2015}, an embeddable $\lambda$Prolog implementation
whose unification is restricted to the decidable higher-order pattern fragment.
Typing rules become clauses in which the meta-language introduces fresh
variables and extends the typing context (\cref{sec:ScopeGraphs}).

\section{\label{sec:hou}Higher-order unification}

This section summarises the higher-order unification (HOU) problems that arise
when elaborating a dependently typed language, and Miller's \emph{pattern
fragment}, the decidable subset of HOU that our implementation targets.

\subsection{Why type checking requires HOU}
Inference in dependently typed languages is triggered by underscores
\texttt{\_}, written by the user or, more often, inserted by the elaborator for
implicit arguments (\cref{sec:statix}). Every underscore is replaced by a fresh
metavariable \texttt{?M}, and whenever a typing rule requires two open
terms to be equal, those metavariables become unknowns in a \emph{unification
problem}. Often this problem is first-order. For example, in Agda
\autocite{norell2009dependently}, checking
$\mathrm{refl}\;\mathbb{N}\;42 : f\;\_ \equiv f\;42$ yields the constraint
$f\;?M \doteq f\;42$, which decomposes on the rigid head $f$ into
$?M \doteq 42$.

Because types may depend on values, however, a metavariable can occur under
binders, where its solution must mention bound variables. Consider a vector
lookup function whose return type is left to inference as in \cref{lst:lookup}.
\begin{lstlisting}[caption={Higher-order constraint arising from an underscore under a binder}, label={lst:lookup}]
lookup : (A: Set) -> (n: Nat) -> (xs: Vec A n) -> (i: Fin n) -> _
lookup A n xs i = ...
\end{lstlisting}
The underscore is in the scope of \texttt{A}, \texttt{n},
\texttt{xs}, and \texttt{i}, so its metavariable $?M$ may depend on them. When
the body is found to return a value of type $A$, this produces the constraint
$?M\;[A\;n\;\mathit{xs}\;i] \doteq A$, which no closed term solves. The unknown
stands for a function, and the problem is higher-order.

\subsection{Metavariable solutions are functions}
Metavariables that depend on their context can be represented as closures with
a suspended substitution \autocite{nanevski2008contextual}, or, following
Miller \autocite{miller_logic_1991}, as functions that are applied to the
distinct bound variables in scope when they are created. We use the latter:
$?M\;[A\;n\;\mathit{xs}\;i]$ becomes $?M\;A\;n\;\mathit{xs}\;i$, at the cost of
an extra beta reduction once $?M$ is solved by a lambda term.

Writing every term in spine form $h\;\vec{e}$, a head $h$ is \emph{rigid} if it
is a constant or bound variable and \emph{flex} if it is a metavariable. A
unification problem $\Gamma \vdash t_1 \doteq t_2$ is then classified by its two
heads \autocite{miller_logic_1991}. \emph{Rigid-rigid} problems are solvable if and only if
the heads coincide and the argument spines unify pairwise. \emph{Flex-rigid} problems $?M\;\vec{e} \doteq t$ require inverting
the application of $?M$, which is non-trivial in general because $\vec{e}$ may
contain arbitrary terms, repeated variables, or other metavariables.
\emph{Flex-flex} problems $?M\;\vec{e} \doteq ?N\;\vec{e'}$ generally have
infinitely many solutions and cannot be committed to without further
information.

\subsection{The pattern fragment}
\label{section:patternfrag}
General HOU is undecidable, and solvable problems need not have a most general
unifier. A problem $\Gamma \vdash ?M\;\vec{e} \doteq t$ is in the \emph{pattern
fragment} when $\vec{e}$ consists of pairwise distinct bound variables (up to
$\eta$-expansion), and the same holds for every metavariable application in
$t$. Miller showed that within this fragment unification is decidable and
yields most general unifiers \autocite{miller_logic_1991}. The solving rule is
direct:
\begin{mathpar}
  \inferrule*[Right=pat-flex-rigid]
    {x_1,\dots,x_n \text{ distinct bound vars} \\\\ \mathrm{FV}(t) \subseteq \{x_1,\dots,x_n\} \\ ?M \notin t}
    {\Gamma \vdash ?M\;x_1\cdots x_n \;\doteq\; t \;\;\rightsquigarrow\;\; ?M := \lambda x_1\cdots x_n.\,t}
\end{mathpar}
Distinct variables make the substitution trivially invertible, the
free-variable (scope) check keeps the solution within $?M$'s context, and
the occurs check prevents cyclic solutions. Flex-flex problems within the
fragment are solved by a fresh metavariable over the intersection of the two
variable lists \autocite{abel_extensions_2018}.

\subsubsection{Outside the pattern fragment}\label{section:outside_pattern_fragment}
A problem falls outside the fragment when a metavariable is applied to a
non-variable term ($?M\;0$), a repeated variable ($?M\;x\;x$), or an unsolved
metavariable. An elaborator can then either fail eagerly, which is
simple and predictable but rejects programs whose constraints would later have
become solvable, or postpone the constraint until other constraints
instantiate the offending metavariables. For example, $?M\;x\;x \doteq x$ has
the two solutions $\lambda x\,y.\,x$ and $\lambda x\,y.\,y$. Eager failure
rejects it, whereas after postponement a later constraint may fix
$?M := \lambda x\,y.\,y$ and reduce the problem to $x \doteq x$. This
\emph{dynamic pattern unification} \autocite{abel_extensions_2018} is used by
the elaborators of Agda and Lean. It is complemented by \emph{pruning}, which
removes a metavariable's dependency on a variable that would otherwise escape
the scope check of \textsc{pat-flex-rigid} \autocite{abel_extensions_2018}.
Neither is integrated in our implementation yet (\cref{sec:future-work}).

\section{\label{sec:Language}A Language with Dependent Types in Statix}

This section presents the dependently typed language that we implement in
Statix.

\subsection{Language}
The language implemented in Statix showcases the powerful features of dependent types. The core of the language is a lambda calculus with Pi types and let bindings. Concretely, the syntax of our language is defined in SDF3:
\begin{lstlisting}[caption={Necessary syntax for dependent types}, language=SDF3]
Expr.Let = [let [ID] = [Expr]; [Expr]]
Expr.Set = "Set"
Expr.Var = ID
Expr.Pi = "(" ID ":" Expr ")" "->" Expr {right}
Expr.Lam = "\\" ID "." Expr
Expr.App = Expr Expr {left}  
Expr.Ann = Expr "::" Expr
\end{lstlisting}

\noindent The language is formed from lambda abstractions, applications, variables, let bindings, Pi types and type annotations. The latter are very important for our bidirectional type checking approach \autocite{dunfield2022bidirectional}. In this method a type checker has two routines: infer and check. Variables, let expressions and applications are inferable, while lambda abstractions need to be checked against a type. Type annotations mark the transition from infer mode to check mode. Lastly, the \texttt{Set} constructor represents the type of types. In our language, \texttt{Set} has type \texttt{Set}. This allows Girard's paradox \autocite{hurkens1995simplification}, which shows that self-referential universes can derive a contradiction. However, the typing of \texttt{Set} is implemented in the language without loss of generality and can easily be extended with universe levels like in Agda. \par
The two routines required for bidirectional typing have the following signatures:
\begin{lstlisting}[language=Statix]
infer : scope * Expr -> (Expr * Expr)
check :  scope * Expr * Expr -> Expr
\end{lstlisting}
Both infer and check take the current scope and an expression from the object language. \texttt{check} also takes a type as an additional argument. Normally, infer would return the inferred type, while check would not return anything since it would either succeed or fail. The extra \texttt{Expr} comes from the fact that both relations refine their input terms, meaning variables get replaced with fresh variables with globally unique names. In \cref{sec:Inference} we will also show how placeholders \texttt{\_} are refined to metavariables. Lastly, the following example represents a valid program in our language:
\begin{lstlisting}
(\T.\x. x) :: (T : Set) -> (t : T) -> T
\end{lstlisting}
We are given an annotated lambda term \texttt{\textbackslash T.\textbackslash x.x} which we can check against \texttt{(T : Set) → (t : T) → T}. The example will type check since we know that T is a type, x has type T and the return types match.

\subsection{Typing rules} In the following we formalise the type checking rules for the language. Since we are working within a bidirectional framework, we use the notation $e \Uparrow T \leadsto e'$ to express that term $e$ is inferred to type $T$ and can be refined to term $e'$. Furthermore, $e \Downarrow T \leadsto e'$ is read similarly, but term $e$ is checked against a given type $T$. We also require a symbol to express equality between two terms: $x \equiv y$.

\begin{mathpar}
  \textbf{Inferred terms} \\
  \inferrule*[Right=Let]{
    s \vdash a \Uparrow A \leadsto a' \quad (x_{fresh}, A)::s \vdash b \Uparrow T \leadsto b'
  }{s \vdash (\mathsf{let}\ x = a;\ b) \Uparrow T \leadsto (\mathsf{let}\ x_{fresh} = a';\ b')}

  \inferrule*[Right=Var]
  {s \vdash \mathsf{getTy}(s, v) = T \quad s \vdash \mathsf{declaredID}(s, v) = v'}
  {s \vdash Var(v) \Uparrow T \leadsto Var(v')}

  \inferrule*[Right=Set]
  {s\vdash}{s \vdash Set \Uparrow Set \leadsto Set}

  \inferrule*[Right=App]
  {s\vdash f \Uparrow (x : A) \rightarrow B \leadsto f' \quad s \vdash e \Uparrow A' \leadsto e' \quad A' \equiv A \quad [x\mapsto e']s \vdash B \Rightarrow_{\beta} R}
  {s \vdash f\ e \Uparrow R \leadsto f'\ e'}

  \inferrule*[Right=Ann]
  {s\vdash T \Downarrow Set \leadsto T' \quad s\vdash e \Downarrow T' \leadsto e'}
  {s \vdash \mathsf{Ann}(e, T) \Uparrow T' \leadsto \mathsf{Ann}(e', T')}

  \\
  \textbf{Checked terms} \\
  \inferrule*[Right=Pi]
  {s \vdash A \Downarrow Set \leadsto A' \quad (x_{fresh}, A')::s \vdash B \Downarrow Set \leadsto B'}
  {s \vdash (x : A) \rightarrow B \Downarrow Set \leadsto (x_{fresh} : A') \rightarrow B'fresh}

  \inferrule*[Right=Lam]
  {(x_{fresh}, A)::s \vdash b \Downarrow B \leadsto b'}
  {s \vdash  \backslash x. b \Downarrow (x : A) \rightarrow B \leadsto \backslash x_{fresh}. b'}

  \inferrule*[Right=Unknown]
  {s \vdash e \Uparrow T' \leadsto e' \quad T' \equiv T}
  {s \vdash e \Downarrow T \leadsto e'}
\end{mathpar}

\subsection{Variables and substitution}\label{sec:substitution}

As outlined in \cref{sec:statix}, a dependently typed checker must track both a
typing context, which maps names to types, and substitutions, which map
names to values for beta reduction. A reference must resolve to the
closest enclosing declaration of the same name, which is exactly what lexical
resolution in a scope graph provides. We therefore represent the context as a
scope graph in which every binder creates a descendant scope that references its
parent via a $P$ edge. For example, the following program generates the
scope graph in \cref{fig:my_label}:

\begin{lstlisting}[caption={let introduces a scope}, label=listing:smalllet]
  let x = Set;
  x :: Set
\end{lstlisting}

\begin{figure}[!ht]
\centering
\resizebox{0.3\linewidth}{!}{%
\begin{circuitikz}
\tikzstyle{every node}=[font=\fontsize{9.1pt}{11.8pt}\selectfont]
\draw  (2.375,11.5) circle (0.875cm) node[ inner xsep=0.080cm, inner ysep=0.085cm, rounded corners=0.020cm] {\fontsize{18.2pt}{23.7pt}\selectfont s1} ;
\draw  (6.875,11.5) circle (0.875cm) node[ inner xsep=0.080cm, inner ysep=0.085cm, rounded corners=0.020cm] {\fontsize{18.2pt}{23.7pt}\selectfont s2} ;
\draw  (1.125,14.125) rectangle (3.5,13.125);
\node[anchor=center, align=center, inner xsep=0.080cm, inner ysep=0.085cm, rounded corners=0.020cm] at (2.3125,13.625) {\fontsize{9.1pt}{11.8pt}\selectfont !hasTy[x, Set]};
\draw [-{Stealth[scale=1.5]}, ] (6,11.5) -- (3.25,11.5)node[pos=0.5, fill={rgb,255:red,255; green,255; blue,255}, fill opacity=1, text opacity=1, inner xsep=0.080cm, inner ysep=0.085cm, rounded corners=0.020cm]{P};
\draw [-{Square[scale=1.5]}, ] (2.375,12.375) -- (2.375,13.125);
\end{circuitikz}
}%
\caption{Scope graph of \cref{listing:smalllet}}
\Description{Two scopes, s1 and s2. Scope s1 holds the declaration !hasTy[x, Set], and s2 has a P edge to its parent s1.}
\label{fig:my_label}
\end{figure}

\noindent When the checker infers the type of a variable it will add a \texttt{hasTy} relation to the scope graph. In Statix, later references of the variable should resolve to this entry using the \texttt{getTy} rule:

\begin{mathpar}
\inferrule*[Right=get-Ty]
{(x = id), P^* \vdash s \stackrel{hasTy}{\mapsto} (id, ty)  }{\mathsf{getTy}(s, x) = ty}
\end{mathpar}

\noindent Following the formalisation of scope graph queries in ``Scopes as
types'' \autocite{van_antwerpen_scopes_2018}, the query starts from scope $s$,
follows paths matching \(P^*\), and returns the type \(ty\) of the closest
\(\mathsf{hasTy}\) declaration whose identifier matches $x$. The same mechanism
accounts for shadowing, imports, and other name-resolution features.

\paragraph{Substitutions.} Besides the typing context, the checker must store
substitutions. Consider an extension of \cref{listing:smalllet} in which
\texttt{x} is used inside a type:

\begin{lstlisting}
  let x = Set;
  \a. a :: Set -> (\T. T) x
\end{lstlisting}

\noindent Checking this program requires type-level computation: applying
\texttt{\textbackslash T. T} to \texttt{x} and then substituting
\texttt{Set} for \texttt{x}. Substituting eagerly would force re-checking and
traversing whole terms, and would lose the link between errors and source
locations that Statix maintains. Normalisation by evaluation
\autocite{abel2007oneuniverse} relies on meta-level functions, which Statix's
first-order terms do not have. We therefore follow a call-by-name strategy
\autocite{plotkin1975call} and store substitutions explicitly in the scope graph,
as done in earlier Statix type checkers
\autocite{van_antwerpen_scopes_2018, none_dependently_2023}. It's worth mentioning that a drawback of call-by-name is that a let-bound variable used several times is
evaluated at every use site. A
 separate relation
\texttt{subst} pairs an \texttt{ID} with a \texttt{Closure(scope, Expr)}, an
expression together with the scope in which its free variables are declared:
\[ \mathsf{subst} : \mathsf{ID} \rightarrow \mathsf{Closure} \]
Closures may themselves contain variables with \texttt{subst} relations in other
scopes, so reduction evaluates them recursively through the primitive
$\mathsf{lookupSubst}$:
\[
\inferrule*[Right=lookup-Subst]
{(x = id), P^* \vdash s \stackrel{subst}{\mapsto} (id, Closure(s', t))}{\mathsf{lookupSubst}(s, x) = Closure(s', t)}
\]

\paragraph{Name capture.} In the substitution
$e[x := t]$, free variables of $t$ must not become bound in $e$. Naive
substitution gets the following example wrong, because the free $y$ is captured
by the binder $y$:
\[
  \texttt{(\textbackslash x.\textbackslash y.x) y} \betared \texttt{\textbackslash y.y}
\]
The usual solution is a nameless representation such as de Bruijn indices.
However, Statix connects names in the syntax to their declarations through
resolution paths, and these names are also the link to editor services such as
go-to-definition and error reporting. Translating bound variables to indices
would discard exactly the names that Statix is designed to reason about.

Instead, our implementation keeps names in the term language, but distinguishes
between two kinds of variable identifiers. User-written variables are
represented by their syntactic names \texttt{Loc(string)}. Internally generated variables are represented by a \texttt{Fresh(scope, string)} constructor, which associates the syntactic name with the scope in which it was declared. Thus, the implementation can preserve the source-level names needed by Statix while still avoiding accidental capture during substitution. Two syntactic variables with the same name will be converted to different fresh variables if and only if their declarations are different (are in different scopes).

Before a term is checked or inferred, the binders relevant to that term are
freshened. Freshening replaces a syntactic binder name by a fresh internal name,
and occurrences bound by that binder are made to refer to the fresh name. For
example, the term

\[
  \texttt{\textbackslash Loc(y). Loc(y)}
\]

\noindent will be internally represented as

\[
  \texttt{\textbackslash Fresh(s, y). Fresh(s, y)}
\]

\noindent where \texttt{Fresh(s, y)} is a fresh name generated for the binder. The printed name may still be \(\texttt{y}\), but the identity used by the type checker is unique.
Consequently, a substitution should never insert a term containing a free
syntactic variable \(\texttt{Loc(y)}\). \texttt{Loc} variables can be captured by binders. In order to resolve the declaration of a \texttt{Loc} variable, the scope graph queries \texttt{lookupSubst} and \texttt{getTy} match the name with the closest lexical match, which should be a \texttt{Fresh} variable already.
In the Statix code we account for this by adding another case for the two queries:
\begin{mathpar}
\inferrule*[Right=get-Ty-Loc]
{(x = \mathsf{toString}(id)), P^* \vdash s \stackrel{hasTy}{\mapsto} (id, ty)  }{\mathsf{getTy}(s, Loc(x)) = ty}
\\
\inferrule*[Right=lookup-Subst-Loc]
{(x = \mathsf{toString}(id)), P^* \vdash s \stackrel{subst}{\mapsto} (id, Closure(s', t))}{\mathsf{lookupSubst}(s, Loc(x)) = Closure(s', t)}
\end{mathpar}
Here \texttt{toString} obtains the original string name from \texttt{Loc} or \texttt{Fresh} constructors. With this representation, the earlier example is handled without relying on
de Bruijn indices:
\begin{align*}
  \texttt{(\textbackslash x.\textbackslash y.x) y}
  &\leadsto
  \texttt{(\textbackslash Fresh(s1, x).\textbackslash Fresh(s2, y).Fresh(s1, x)) Fresh(s3, y)} \\
  &\betared \texttt{\textbackslash Fresh(s2, y).Fresh(s3, y)}
\end{align*}
The binder \texttt{y} and the free variable \(\texttt{y}\) are converted to different identifiers, even though they may have the same surface spelling. Therefore, the free variable remains free after substitution.

\subsection{Beta reduction}
\label{sec:beta-reduction}

The checker needs two reduction routines. Weak head normalisation (whnf)
reduces only the head of a term. For instance, $(\lambda x.\ x)\ Set$ reduces to $Set$,
whereas $\lambda x.\ ((\lambda y.\ y)\ x)$ is already in weak head normal form.
Our Statix implementation performs head reduction with an explicit argument
spine of closures. Let-bindings and beta-redexes do not substitute into the
body. Instead, they extend the current scope with a delayed \texttt{subst}
binding for a fresh name, and variables are reduced only when
$\mathsf{lookupSubst}$ finds such a binding. Full normalisation first computes
the weak head normal form and then normalises the immediate subexpressions,
continuing under binders. Most typing rules only need to inspect the outermost
constructor of a type, so the checker uses whnf. Full normalisation is used to
display types and to compute the codomain of a Pi type after application, so
that \texttt{f 1 2} with
\texttt{f :: (x : Nat) -> (y : Nat) -> (Fin x, Fin y)} has type
\texttt{(Fin 1, Fin 2)} rather than a type with pending substitutions.
\Cref{app:reduction} gives the complete rules.

\subsection{Equality}
Following Martin-L{\"o}f type theory \autocite{martinlof1984intuitionistic},
equality is a type constructor rather than a boolean test. $x \equiv y$ is a
type for any $x, y$ of the same type, and its only canonical inhabitant is
$\mathsf{refl}$, which proves $x \equiv y$ exactly when $x$ and $y$ are
\emph{definitionally equal}, that is, equal up to reduction.

In our language the equality type is written
\texttt{==} (e.g.\ \texttt{Set == Set}), and checking it requires both sides to
have the same type. Reflexivity is built into the syntax as \texttt{refl}, a
checked term whose expected type must be $x == y$ with $x$ unifying with $y$.
Unlike in Martin-L{\"o}f's formulation, \texttt{refl} takes no arguments. This
loses no generality, because they can always be recovered from the expected
type:
\begin{mathpar}
  \inferrule*[Right=Eq]
  {s \vdash x \Uparrow A \leadsto x' \quad s \vdash y \Downarrow A \leadsto y'}
  {s \vdash x == y \Downarrow Set \leadsto x'==y'}
  
  \and

  \inferrule*[Right=Refl]{s \vdash x \equiv y}{s \vdash \mathsf{refl} \Downarrow x == y}
\end{mathpar}
For example, checking \texttt{(\textbackslash x. refl) :: (x : Set) -> (x == x)}
only requires unifying $x$ with itself, which holds trivially.

\subsection{Statements and forward references}

To make definitions convenient, programs consist of zero or more statements
optionally followed by a single expression:
\begin{lstlisting}[language=SDF3, caption=Syntax for statements]
Start.Program = [[Stmt*] [Expr]]
Start.ProgramOnly = [[Stmt*]]
  
Stmt.Def = [def [ID] : [Expr]; [ID] = [Expr];]
Stmt.Postulate = [postulate [ID]: [Expr];]
\end{lstlisting}
A postulate attaches a type to a name without a value, so beta reduction treats
the name as irreducible. A definition attaches both a type and a body.

Unlike the C language, where top-level
definitions may only refer to earlier ones, languages such as Java allow
\emph{forward references} between top-level definitions. Ad-hoc compilers
typically implement this with two passes: one that collects signatures and one
that checks bodies. With scope graphs no extra pass is needed. The Statix
solver delays a query until it is certain that its result cannot change, that
is, until no more bindings can be added to the scopes it searches. All
statements share a single top-level scope $S_{stmt}$ and are processed in
program order. Each checked signature adds a \texttt{!hasTy} binding to
$S_{stmt}$, and a query for a name that has not been declared yet is simply delayed.
Once Statix establishes that $S_{stmt}$ cannot be extended further, every delayed
query resolves, either successfully or with an error. Consider the following
program, where the body of \texttt{g} refers to \texttt{f}, \texttt{suc}, and
\texttt{zero} before they are declared:

\begin{lstlisting}[caption=Forward references between statements, label=listing:forward-references]
postulate Nat : Set;

def g : Nat;
g = f (suc zero);

def f : Nat -> Nat;
f = \n. suc n;

postulate suc : Nat -> Nat;
postulate zero : Nat;
\end{lstlisting}
The checker adds bindings for \texttt{Nat} and for the signature of \texttt{g}.
Checking the body of \texttt{g} then produces queries for the types of
\texttt{f}, \texttt{suc}, and \texttt{zero}, which the solver delays. As the
remaining statements add \(\texttt{hasTy}(f, Nat \to Nat)\),
\(\texttt{hasTy}(suc, Nat \to Nat)\), and \(\texttt{hasTy}(zero, Nat)\), the
delayed queries resume and \texttt{f (suc zero)} is checked against
\texttt{Nat}. Constraints are thus emitted in program order but resolved in
dependency order.

The same mechanism supports mutually recursive
definitions, such as \texttt{g = \textbackslash n. f (suc n)} and
\texttt{f = \textbackslash n. g n}, as long as the cycle is only in the bodies.
The binding for each signature is added before its body is checked, so the body
of \texttt{g} waits only until the signature of \texttt{f} has been processed.
If the mutual dependency appears in the signatures themselves, neither binding
can be added before the other is resolved, and the current implementation
rejects the program.

\subsection{Modules}

Modules are a second source of non-lexical scoping in our language. We treat
them purely as name-resolution constructs, since a module is a named scope whose
declarations can be reached through qualified names such as \texttt{A.B.y} or
made available for unqualified lookup by opening the module. The language
supports module declarations, nesting, qualified access, and \texttt{open}
statements:

\begin{lstlisting}
module A {
  def x : Set;
  x = ...
  module B {
    def y : Set;
    y = ...
  }
}
module C {
  open A;
  def z : Set;
  z = x;
}
let w = A.B.y;
\end{lstlisting}

\noindent A nested module such as \texttt{B} can refer to the declarations of
its enclosing module through ordinary lexical lookup. Resolving \texttt{A.B.y}
resolves \texttt{A}, then \texttt{B} inside the scope of \texttt{A}, and finally
\texttt{y} inside the scope of \texttt{B}. Opening \texttt{A} in \texttt{C}
makes \texttt{x} visible in \texttt{C} although \texttt{A} is not a lexical
parent of \texttt{C}, which is the main source of non-lexical scoping.

Declaring and opening a module are statements:

\begin{lstlisting}[language=SDF3, caption=Syntax for module statements]
Stmt.Module = [module [ID] { [Stmt*] }]
Stmt.Open = [open [ID];]
\end{lstlisting} 
\paragraph{Module declaration.} Declaring a module creates a binding in the scope
in which it is defined, so that it can be referred to by name. The module's body
is checked in a child scope linked to the enclosing scope via a $P$ edge, and a
new relation \texttt{!modBind[ID, scope]} associates the module name with that
body scope. Because the body scope is a sibling of other scopes rather than a
parent, primitives such as \texttt{getTy} and \texttt{lookupSubst} never enter
a module accidentally.

\paragraph{Opening modules.} A new primitive
\texttt{getModule : (scope, ID) -> scope} resolves a module name by querying
\texttt{modBind} along paths $P^*$, preferring the lexically closest module.
Opening the module then adds an $I$ edge from the current scope to the module's
scope. Using a separate label for imports lets us distinguish names resolved
lexically from names resolved through an import. \Cref{fig:scopegrahimport}
shows the scope graph for the following program:
\begin{lstlisting}[caption={Opening a module}, label=lst:moduleresolution]
module B {
  postulate x : Set;
}
module A {
  open B;
  x
}
\end{lstlisting}

\begin{figure}
\centering
\resizebox{0.5\linewidth}{!}{%
\begin{circuitikz}
\tikzstyle{every node}=[font=\fontsize{8.0pt}{10.4pt}\selectfont]
\draw  (2.375,11.5) circle (0.875cm) node[ inner xsep=0.080cm, inner ysep=0.085cm, rounded corners=0.020cm] {\fontsize{18.2pt}{23.7pt}\selectfont $s_{top}$} ;
\draw  (2.375,8.5) circle (0.75cm) node[ inner xsep=0.080cm, inner ysep=0.085cm, rounded corners=0.020cm] {\fontsize{18.2pt}{23.7pt}\selectfont $s_A$} ;
\draw [ rounded corners = 1.2] (1,13.875) rectangle (3.625,13.125);
\node[anchor=center, align=center, inner xsep=0.080cm, inner ysep=0.085cm, rounded corners=0.020cm, text opacity=1] at (2.3125,13.5) {\fontsize{8.0pt}{10.4pt}\selectfont {\color[RGB]{0,115,33}$!modBind["A", s_A]$}};
\draw [-{Stealth[scale=1.5]}, ] (2.375,9.25) -- (2.375,10.625)node[pos=0.5, fill={rgb,255:red,255; green,255; blue,255}, fill opacity=1, text opacity=1, inner xsep=0.080cm, inner ysep=0.085cm, rounded corners=0.020cm]{P};
\draw [-{Square[scale=1.5]}, ] (2.375,12.375) -- (2.375,13.125);
\draw  (5.375,8.5) circle (0.75cm) node[ inner xsep=0.080cm, inner ysep=0.085cm, rounded corners=0.020cm] {\fontsize{18.2pt}{23.7pt}\selectfont $s_B$} ;
\draw [-{Stealth[scale=1.5]}, ] (5.125,9.25) -- (3.125,11)node[pos=0.5, fill={rgb,255:red,255; green,255; blue,255}, fill opacity=1, text opacity=1, inner xsep=0.080cm, inner ysep=0.085cm, rounded corners=0.020cm]{P};
\draw [ color={rgb,255:red,253; green,0; blue,0}, draw opacity=1, -{Stealth[scale=1.5]}, ] (3.125,8.5) -- (4.625,8.5)node[pos=0.5, fill={rgb,255:red,255; green,255; blue,255}, fill opacity=1, text opacity=1, inner xsep=0.080cm, inner ysep=0.085cm, rounded corners=0.020cm, text opacity=1]{{\color[RGB]{233,0,0}I}};
\draw [-{Square[scale=1.5]}, ] (3.25,11.625) -- (4.125,11.625);
\draw [ rounded corners = 1.2] (4.125,12) rectangle (6.75,11.25);
\node[anchor=center, align=center, inner xsep=0.080cm, inner ysep=0.085cm, rounded corners=0.020cm, text opacity=1] at (5.4375,11.625) {\fontsize{8.0pt}{10.4pt}\selectfont {\color[RGB]{22,118,0}$!modBind["B", s_B]$}};
\draw [-{Square[scale=1.5]}, ] (6.125,8.5) -- (7.25,8.5);
\draw [ rounded corners = 1.2] (7.25,8.875) rectangle (9.625,8.125);
\node[anchor=center, align=center, inner xsep=0.080cm, inner ysep=0.085cm, rounded corners=0.020cm, text opacity=1] at (8.4375,8.5) {\fontsize{8.0pt}{10.4pt}\selectfont {\color[RGB]{0,87,189}!hasTy["x", Set]}};
\draw  (2.375,5.875) circle (0.625cm);
\draw [-{Stealth[scale=1.5]}, ] (2.375,6.5) .. controls (2.375,7.25) and (2.375,7.125) .. (2.375,7.75) node[pos=0.5, fill={rgb,255:red,255; green,255; blue,255}, fill opacity=1, text opacity=1, inner xsep=0.080cm, inner ysep=0.085cm, rounded corners=0.020cm]{P};
\end{circuitikz}
}%
\caption{Resulting scope graph of \cref{lst:moduleresolution}}
\Description{The top-level scope s_top holds the module bindings !modBind["A", s_A] and !modBind["B", s_B]. The module scopes s_A and s_B each have a P edge to s_top. Scope s_B holds !hasTy["x", Set], and s_A has an I edge to s_B created by opening B. A further scope inside A has a P edge to s_A.}
\label{fig:scopegrahimport}
\end{figure}
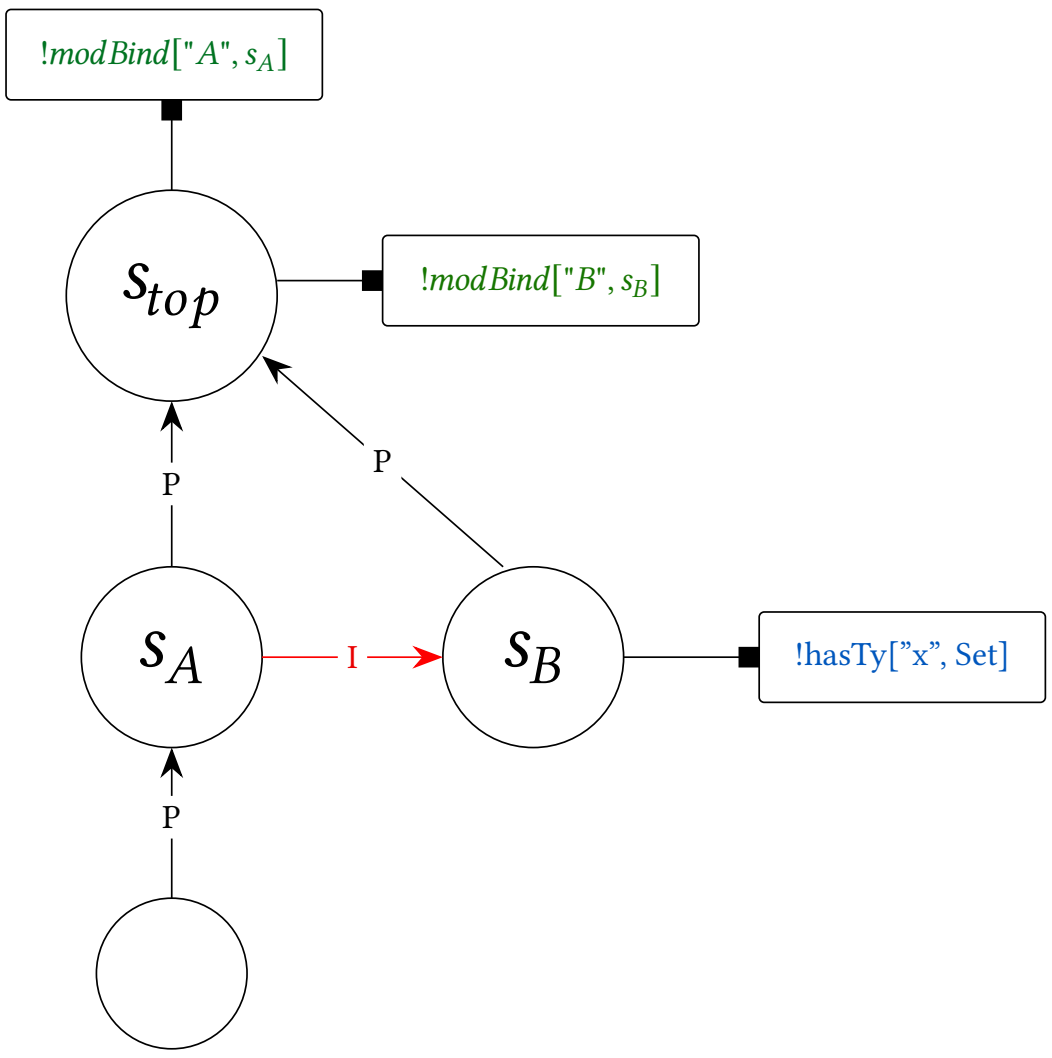

\paragraph{Name resolution.} With the new edge, \texttt{getTy} and
\texttt{lookupSubst} accept paths of the form $P^* I?$, so resolution may walk
at most one import. Local and imported declarations of the same name may then
conflict. Agda lets users hide names when opening a module, whereas OCaml prefers local
names over imported ones. We want to follow the OCaml convention, but Statix's prefix-based path ordering cannot express this. With the label
order $P < I$ it correctly prefers $PPP$ over $PPI$, but when a name is only
reachable through imports it would prefer $PPI$ over the closer import $PI$. We
therefore resolve names in two phases: first along $P^*$ only, and, if no
declaration is found, along $P^* I$, preferring the shortest path in both
phases.

\section{\label{sec:Inference}Inference and Unification}
A practical type checker should aim to infer the type of as many expressions as possible. The bidirectional approach highlighted in \cref{sec:Language} is able to infer the type of variables, let expressions and applications. However, implementations of dependently typed languages also offer the possibility of inferring terms that the user omits. In this section, we add holes to the
language and solve them with higher-order pattern unification.

\subsection{Typed holes}
Typed holes are the mechanism for creating an unsolved variable that the checker knows to have a certain type. In our language, there is syntax that allows users to explicitly create holes:
\begin{lstlisting}[language=SDF3]
Expr.Hole = "_"
\end{lstlisting}
Holes are expressions in the language, but are expected to be solved by the checker into a concrete term. This process is known in the literature as elaboration \autocite{demoura2015elaboration}. Elaboration in dependently typed languages is very complex and may be used for more than solving holes. For instance, in Agda the elaborator can insert holes in places where implicit arguments are expected and the user can omit them in the surface syntax. The elaboration component of our Statix type checker is represented by refinement of terms via the infer and check routines. Both check and infer will refine holes into metavariables. Because our language performs higher-order unification, this refinement process is necessary to capture the dependencies of the hole. Dependencies are bound variables that are in scope when the hole is created, and are allowed to appear in the solution of the metavariable. Dependencies are captured by applying them to the metavariable in the resulting refined term. As an example, consider the creation of the hole: 
\begin{lstlisting}
postulate A : Set;
postulate f : (x : A) -> (y : A) -> (x == y) -> A;

(\x. f x _ refl) :: A -> A
\end{lstlisting} 
The expected type for the hole is \texttt{A}. Furthermore, the only bound variable that it can depend on is \texttt{x}. Then, the elaboration of this hole will produce the following internal representation:
\begin{lstlisting}
postulate A : Set;
postulate f : (x : A) -> (y : A) -> (x == y) -> A;

(\x. f x (?m x) refl) :: A -> A
\end{lstlisting}
where \texttt{?m x :: A}. It is interesting to examine the type of the newly created metavariable $?m$. We observe that it should be a function type since it is applied to $x$. In this case $?m : (x : A) \rightarrow A $. For the general case, a hole of type $T$ will be refined to a metavariable $?m$ with dependencies $x_1:A_1, x_2:A_2, \dots$ where $?m : (x_1 : A_1) \rightarrow (x_2 : A_2) \rightarrow \dots \rightarrow T$. Note that identifiers $x_1, x_2$ may appear freely in $T$, since the type of $?m$ can be dependent. \par

Bidirectional type checking can easily support holes. If we are in check mode and the term is a hole, then the type is known and we can create the metavariable accordingly. If we encounter a hole in infer mode, we do not know which type should be used. We can create another hole of type $\mathsf{Set}$ to represent the unsolved type of the former hole. The hole for the type might be solved from later constraints, otherwise the checking of the program will fail.

\subsection{Scoping of metavariables}
\label{sec:scopingmetas}
Supporting metavariables reveals a unique challenge regarding scoping. A metavariable can be in one of two states: solved or unsolved. This affects how beta reduction works in the language. Recall that weak head normalisation is performed by the rule \texttt{whnf : scope * Expr -> (scope * Expr)}. In one scope $s$, reducing a metavariable gets stuck because it is unsolved, while in another scope $s'$ the metavariable should be reduced to its solution. We show the following example where this behaviour occurs:
\begin{lstlisting}
def f: (T : Set) -> (x : Nat) -> (P : (y : T) -> x==0) -> Vec T x
...

f Set _ (\n. refl)
\end{lstlisting}
We call $s$ the scope in which the \texttt{\_} is refined to a metavariable $?m$ and bound to $x$. Consider $s'$ to be the scope in which \texttt{refl} is type checked against \texttt{x == 0}. $s'$ is a descendant of $s$, although not a direct one. This scope generates the constraint that $x$ should unify with 0, which gives the solution $?m = 0$. However, when the return type \texttt{Vec T x} is reduced, we are in a scope $s_{ret}$ that is not a descendant of $s'$. $s_{ret}$ will see the bindings for \texttt{P}, \texttt{x} and \texttt{T}, but it cannot see bindings created in $s'$ (such as $y$). Bindings in Statix are immutable, so the original binding for $x$ has the unsolved metavariable, and therefore when \texttt{Vec T x} is reduced we are not able to substitute 0 for $x$. It follows that a form of non-lexical scoping is required in order to accurately model metavariables. Metavariables should act as global objects, which once solved should be visible in all scopes.

\subsection{Metavariables in scope graphs}\label{sec:metas-in-scope-graphs}
In this section we will discuss how metavariables fit within the scope graph framework. We will also examine different approaches to model a binding that can change its value over time. 
\paragraph{Bootstrapping Statix unification.} When using scope graphs, the bindings that we create in a scope are immutable. However, an ideal approach for handling metavariables would create a binding for the unsolved state, which is later modified in place when the solution becomes available. Similar behaviour is present in Statix's own unification variables. In Statix, users can create unification variables with an unknown value. Statix's solver accumulates eventual equality constraints that involve this variable and can perform first-order unification to solve them. For instance, we can create the binding \texttt{!subst[?m, A]}, where \texttt{A} is an unknown Statix unification variable. Later constraints on \texttt{A} such as \texttt{A == Set} will update the state of the variable to solved, with value \texttt{Set}.
More importantly, the new state of \texttt{A} will also be visible in the binding that we created for the metavariable. 
This approach settles how we can solve a metavariable, and make the solution visible for later reductions. However, it does not solve the issue of knowing if a metavariable is unsolved and therefore should not be reduced. Suppose that we want to replace $?m$ with \texttt{A} as part of a reduction. Statix will delay the result of the reduction because the value of \texttt{A} might change. Even if \texttt{A} is later solved, at the moment we performed the reduction the correct result would have been to return the metavariable. Unfortunately, there is no way to interact with Statix's solver and query whether \texttt{A} is solved or not. Therefore, this solution is not currently viable in Statix.

\paragraph{Modelling a global mutable scope.} In \cref{sec:scopingmetas}, we discussed that metavariables should live in a mutable global scope. This is not a native Statix feature, but can be simulated with scope graphs. With this approach we start by creating a completely different scope from the lexical scopes used for type checking. Mutation is implemented by extending the original scope with a child scope that contains the updated binding. The idea is similar to the append-only log \autocite{rosenblum1992logstructured} where updates are recorded sequentially in a file instead of modifying the structure in place. This method can reveal the entire history of changes that happened on metavariables. The history is represented as a linear chain\footnote{Each scope has a single parent and at most one descendant.} of scopes and only the reference to the lowest descendant is needed to access all bindings. We will call the lowest scope in the chain $s_{meta}$.

In Statix, we represent the two possible states of metavariables by two different relations:
\begin{enumerate}
  \item \texttt{!hasTy[?m, T]} is re-used to represent that a metavariable \texttt{?m} of type T exists. If this is the only relation in which \texttt{?m} appears, it follows that the metavariable is not instantiated.
  \item \texttt{!isInst[?m, V]} represents an instantiation of \texttt{?m} with expression \texttt{V}.
\end{enumerate}
The chain of meta scopes will be connected by $M$ edges. \Cref{fig:sgmetas1} shows the resulting scope graph after creating a metavariable of type Set $\rightarrow$ Set, which is later instantiated with $\backslash$x. Set:
\begin{figure}[ht]
\centering
\resizebox{0.35\linewidth}{!}{%
\begin{circuitikz}
\tikzstyle{every node}=[font=\fontsize{6.3pt}{8.1pt}\selectfont]
\draw  (-9.625,11.75) circle (0.75cm);
\draw  (-9.625,9.125) circle (0.75cm);
\draw  (-9.625,6.5) circle (0.75cm);
\draw  (-9.625,3.875) circle (0.75cm) node[ inner xsep=0.080cm, inner ysep=0.085cm, rounded corners=0.020cm, text opacity=1] {\fontsize{8.0pt}{10.4pt}\selectfont {\color[RGB]{4,4,3}$s_{meta}$}} ;
\draw [color={rgb,255:red,223; green,17; blue,255}, draw opacity=1, -{Stealth[scale=1.5]}, ] (-9.625,9.875) -- (-9.625,11)node[pos=0.37, fill={rgb,255:red,255; green,255; blue,255}, fill opacity=1, text opacity=1, inner xsep=0.080cm, inner ysep=0.085cm, rounded corners=0.020cm, text opacity=1]{{\color[RGB]{213,45,255}$M$}};
\draw [color={rgb,255:red,223; green,17; blue,255}, draw opacity=1, -{Stealth[scale=1.5]},] (-9.625,7.25) -- (-9.625,8.375)node[pos=0.43, fill={rgb,255:red,255; green,255; blue,255}, fill opacity=1, text opacity=1, inner xsep=0.080cm, inner ysep=0.085cm, rounded corners=0.020cm, text opacity=1]{{\color[RGB]{213,45,255}$M$}};
\draw [color={rgb,255:red,223; green,17; blue,255}, draw opacity=1, -{Stealth[scale=1.5]},] (-9.625,4.625) -- (-9.625,5.75)node[pos=0.41, fill={rgb,255:red,255; green,255; blue,255}, fill opacity=1, text opacity=1, inner xsep=0.080cm, inner ysep=0.085cm, rounded corners=0.020cm, text opacity=1]{{\color[RGB]{213,45,255}$M$}};
\draw  (-7.5,9.375) rectangle (-5,8.875);
\node[anchor=center, align=center, inner xsep=0.080cm, inner ysep=0.085cm, rounded corners=0.020cm, text opacity=1] at (-6.25,9.125) {\fontsize{6.3pt}{8.1pt}\selectfont {\color[RGB]{0,80,255}!hasTy[?m, Set $\rightarrow$ Set]}};
\draw  (-7.375,6.75) rectangle (-5.25,6.25);
\node[anchor=center, align=center, inner xsep=0.080cm, inner ysep=0.085cm, rounded corners=0.020cm, text opacity=1] at (-6.3125,6.5) {\fontsize{6.3pt}{8.1pt}\selectfont {\color[RGB]{213,45,255}!isInst[?m, $\backslash$x. Set]}};
\draw [-{Square[scale=1.5]}, ] (-8.875,9.125) -- (-7.5,9.125);
\draw [-{Square[scale=1.5]}, ] (-8.875,6.5) -- (-7.375,6.5);
\end{circuitikz}
}%
\caption{Example scope graph with metavariables}
\Description{A vertical chain of four metavariable scopes connected by M edges, each pointing to the scope above it. The second scope holds !hasTy[?m, Set -> Set], the third holds !isInst[?m, \textbackslash x. Set], and the lowest scope is s_meta.}
\label{fig:sgmetas1}
\end{figure}
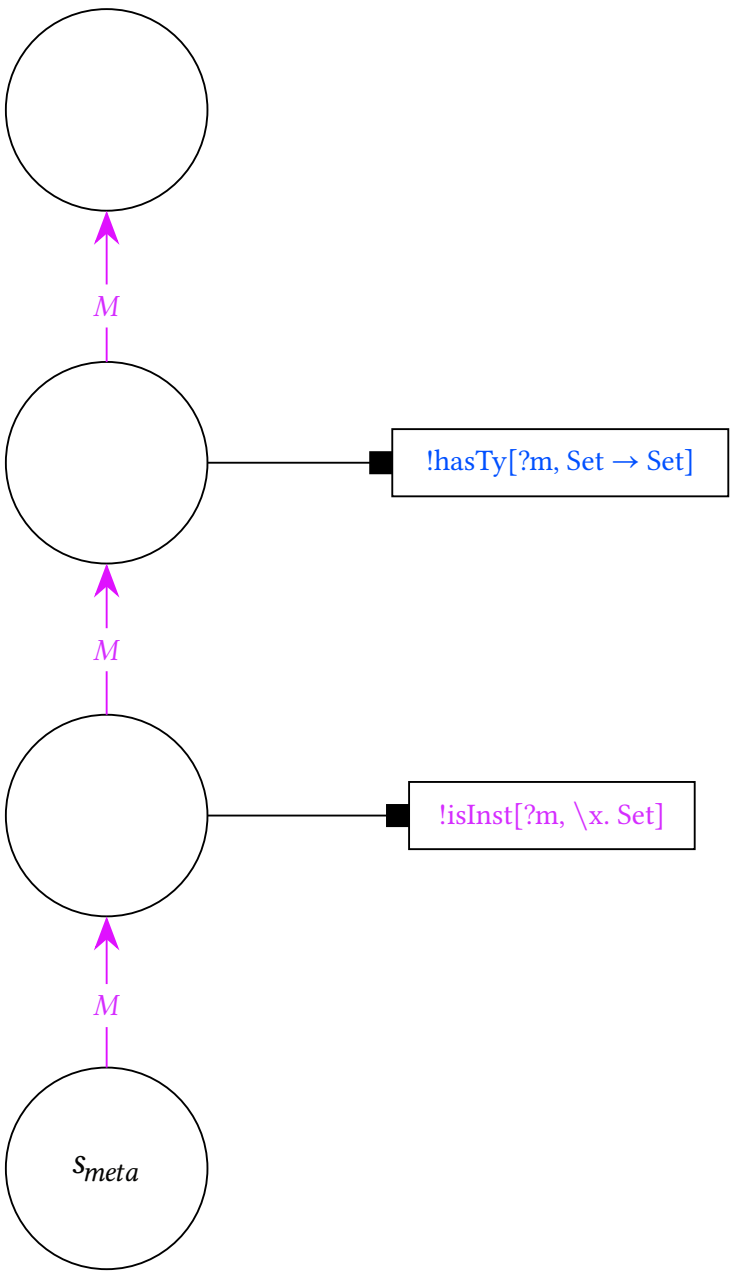

\paragraph{State pattern in a language without mutability.} Both the check and infer routines will have to manage and mutate the metavariable scope. Statix is a functional constraint language that does not provide a way to store a mutable variable. Therefore, check and infer will have to receive $s_{meta}$ as input and return the potentially modified chain $s_{meta}'$. This is a standard pattern in functional languages called the state monad pattern, where computations are modelled as functions from an initial state to a value paired with a final state \autocite{wadler1995monads}. Every rule that can create or instantiate metavariables will apply this pattern.

\paragraph{Interaction with name resolution.} Metavariables are also a form of identifier. They are uniquely identified by the scope in which they were created, they have a type and optionally a value. The \texttt{Id} sort is extended with constructor \texttt{Meta : scope -> Id}, which receives the unique scope reference of the metavariable.
Like all the other identifiers, the primitives we designed for name resolution should be able to interact with the metavariable scope. For instance, \texttt{getTy : scope * Id -> Expr} should be able to obtain the type of any identifier, including metavariables. We therefore extend \texttt{getTy} to take $s_{meta}$ as an additional parameter, which is used when the given identifier is a metavariable. We have also implemented a similar rule for obtaining the instantiation of a metavariable.

\subsection{Higher-order pattern unification in Statix}
In the previous sections we have laid the necessary foundation for managing metavariables in the scope graph framework. In the following we will discuss how higher-order pattern unification can be implemented using these building blocks.\par
Unification is a procedure that might be used when trying to establish that two terms are equal. If those terms contain metavariables, we will obtain different constraints on them. Equality is required in many places in our type checker, for example when checking that the inferred type of a term matches its annotation, or that two terms are definitionally equal. We define equality as a Statix rule with the following signature:

\begin{lstlisting}[language=Statix]
equal : scope * (scope * Expr) * (scope * Expr) -> scope
equal (sMeta, (sA, A), (sB, B)) = ...
\end{lstlisting}

The \texttt{equal} rule takes three parameters: the reference to $s_{meta}$, a closure of term A, and a closure of term B. Notice that the rule is expected to return a scope, namely a new reference to $s_{meta}$. If unification is performed, it will mutate the metavariable scope. Furthermore, if we discover that A and B are not equal, the rule will fail and type checking will not recover. \par

The equality rule first reduces both terms to weak head normal form. Depending on the heads of the two terms, the problem falls into one of the three cases discussed in \cref{sec:hou}:
\begin{itemize}
  \item Rigid-Rigid
  \item Flex-Rigid
  \item Flex-Flex
\end{itemize}
It is also helpful to convert A and B to spine form representation after reducing to weak head normal form. In spine form, a term is written as a head applied to a list of arguments,
$hd\ [arg_1, arg_2, \dots]$, instead of as nested applications
$App(App(hd, arg_1), arg_2)\dots$. 
Dealing with Rigid-Rigid problems is done by pattern matching on all the possible rigid heads in the language. A and B should have the same head but can have different arguments, meaning we need to recursively check for the equality of the arguments (full decomposition rules are given in \cref{fig:decomp-rules}). It is important to mention that before pattern matching on the arguments of $\equiv$, the checker will reduce to weak head normal form. This makes sure that substitutions we saved are performed when needed. \par

\begin{figure}
\begin{mathpar}
  \inferrule*[Right=Set]
  {\quad}
  {s_1, s_2 \vdash Set \equiv Set}
  
  \and
  
  \inferrule*[Right=refl]
  {\quad}
  {s_1, s_2 \vdash refl \equiv refl}

  \and

  \inferrule*[Right=Eq]
  {s_1, s_2 \vdash A \equiv C, \quad B \equiv D}
  {s_1, s_2 \vdash (A==B) \equiv (C==D)}

  \and

  \inferrule*[Right=Var]
  {s_1, s_2 \vdash x \equiv y}
  {s_1, s_2 \vdash Var(x) \equiv Var(y)}

  \and

  \inferrule*[Right=Lam]
  {\alpha\ \mathsf{fresh} \quad [x\mapsto \alpha]s_1, [y\mapsto \alpha]s_2 \vdash A \equiv B }
  {s_1, s_2 \vdash \backslash x. A \equiv \backslash y. B}

  \inferrule*[Right=Pi]
  {\alpha\ \mathsf{fresh} \quad s_1, s_2 \vdash A \equiv C \quad [x\mapsto \alpha]s_1, [y\mapsto \alpha]s_2 \vdash B \equiv D }
  {s_1, s_2 \vdash (x:A)\rightarrow B \equiv (y:C)\rightarrow D}

  \inferrule*[Right=Ann]
  {s_1, s_2 \vdash e_1 \equiv e_2}
  {s_1, s_2 \vdash \mathsf{Ann}(e_1, T) \equiv \mathsf{Ann}(e_2, T')}

  \inferrule*[Right=Stuck-terms]
  {s_1, s_2 \vdash e_1 \equiv e_2 \quad s_1, s_2 \vdash x_1 \equiv y_1, x_2 \equiv y_2, \dots }
  {s_1, s_2 \vdash e_1\ \vec{x} \equiv e_2\ \vec{y}}
\end{mathpar}
\caption{Decomposition rules for rigid-rigid unification}
\Description{Inference rules Set, refl, Eq, Var, Lam, Pi, Ann and Stuck-terms, which reduce equality of two terms with the same rigid head to equality of their subterms.}
\label{fig:decomp-rules}
\end{figure}

Flex-Rigid problems require more careful handling. In general such constraints can either be solved, fail or be postponed. Our implementation cannot currently postpone constraints as it is not clear how to do so in Statix. However, we can recognise the cases where such a constraint can be successfully solved or should fail. Considering the problem to be in the form $?M\;\vec{x} \equiv R$, we perform the checks required by the higher-order pattern unification algorithm:
\begin{enumerate}
  \item \emph{Occurs check}: We obtain the free variables of the rigid term $R$ and check that $?M$ does not appear in them.
  \item \emph{Pattern check}: All arguments that $?M$ is applied to should be in the pattern fragment, namely they should all reduce to variables that are bound in this scope (bound variables).
  \item \emph{Linearity check}: After pattern check, we need to ensure that the bound variables are all unique.
  \item \emph{Scope check}:
    Compute the free variables \(FV(R)\) and verify that they are contained in
    the set of variables visible from the scope in which \(?M\) was created.
   
\end{enumerate}

To implement these checks in Statix we require functions to reveal the free variables of a term and to obtain the binders that we are under in the current scope. Obtaining the free variables from term $R$ is easy to do in our Statix representation. Free variables will have a \texttt{Fresh} constructor and will not be under a binder with the same name in $R$. Bound variables are obtained by querying for the \texttt{binder} relation starting from the current scope in which we perform the unification. This will return a list of all binders that we are under when unifying. Furthermore, all arguments that $?M$ is applied to should be elements of this list. If all the above conditions are met, we can invert and obtain the solution for $?M$. The solution will have the form: $\backslash x_1.\ \backslash x_2.\ \backslash \dots R$ and is guaranteed to be well-scoped. \par

Flex-Flex problems are hard to deal with in Statix. Without the ability to postpone problems we need an approximation to this scenario. The only problem we can solve with certainty is of the form $?M \equiv ?N$, where we unify two different metavariables with no arguments. The solution is to make one metavariable equal to the other. For all other flex-flex problems, type checking fails and reports a flex-flex case.

\subsection{Discussion}
\label{sec:inference-discussion}

The implementation presented in this section demonstrates that higher-order pattern unification can be integrated with a type checker that represents name binding using scope graphs. In particular, the scope graph provides the information required to determine which bound variables a metavariable may depend on. However, this integration has one main limitation: higher-order constraints cannot be
postponed. Higher-order pattern unification is most useful in an elaborator
that can set aside constraints it cannot solve yet and reconsider them once
more metavariables are instantiated. Our implementation has no such mechanism,
so a flex-rigid constraint is solved only if it already satisfies the pattern
conditions, and a constraint that might become a pattern later is rejected.
Flex-flex constraints are limited in the same way (\cref{sec:future-work}).

\section{\label{sec:ScopeGraphs}A comparison of scope graphs and HOAS}

Our Statix implementation represents binding explicitly in scope graphs. This
suits constructs whose visibility does not follow the nesting of the abstract
syntax tree, such as modules, but it also means that substitution,
$\alpha$-renaming, and higher-order unification must be implemented over a
first-order representation of terms. To see how the implementation changes when
binders and metavariables are primitive, we implement the core of the same
language in Elpi, a dialect of $\lambda$Prolog designed for manipulating syntax
with binders and unification variables \autocite{dunchev_elpi_2015}. Elpi
supports higher-order abstract syntax (HOAS), in which object-language binders
are represented by meta-language binders \autocite{pfenning_higher-order_nodate},
so substitution and $\alpha$-renaming are delegated to the Elpi runtime.

\subsection{Logic programming in Elpi}

An Elpi program consists of relations defined by logical clauses, whose
predicate declarations may specify the input and output modes of their
arguments. The main judgments of our type checker are:

\begin{lstlisting}[language=Elpi, caption={The principal relations of the Elpi type checker},
label={lst:elpi-judgements}]
pred infer i:tm, o:tm, o:tm.
pred check i:tm, i:tm, o:tm.
pred whnf i:tm, o:tm.
pred conv i:tm, i:tm.
\end{lstlisting}

As in Statix, \lstinline|infer T T' A| states that the source term
\lstinline|T| elaborates to \lstinline|T'| and synthesises type \lstinline|A|,
and \lstinline|check T A T'| checks \lstinline|T| against \lstinline|A| and
elaborates it to \lstinline|T'|. Separating source from elaborated terms allows
occurrences of \lstinline|hole| to be replaced by Elpi unification variables.
Clause variables are implicitly universally quantified. During proof search,
Elpi selects a clause whose conclusion unifies with the goal and proves its
premises, so unification serves both to match inputs and to construct outputs.

\paragraph{Generic and existential variables.}
Elpi distinguishes eigenvariables, introduced by \lstinline|pi x\ Goal|, from
unification variables, introduced by \lstinline|sigma M\ Goal|. The
\lstinline|pi| quantifier introduces a fresh rigid constant that cannot be
unified with an arbitrary term, which makes it suitable for representing an
object-language variable while traversing a binder. The position of the
quantifiers determines which variables a solution may mention:
\lstinline|pi x\ sigma M\ M = x| succeeds because \lstinline|M| is introduced
while \lstinline|x| is in scope, whereas \lstinline|sigma M\ pi x\ M = x| fails
because \lstinline|M| may not capture a variable introduced after it. An outer
metavariable may still depend on a later binder when it is applied to it: in
\lstinline|sigma M\ pi x\ M x = x|, Elpi solves \lstinline|M| with
\lstinline|x\ x|. This is exactly the representation of metavariables from
\cref{sec:hou}. A hole below the binders \lstinline|A| and \lstinline|x| becomes
\lstinline|M A x|, whose solution may depend on either binder but not on any
variable that was out of scope when the metavariable was created.

\paragraph{Hypothetical clauses.}
The typing context is represented by hypothetical clauses rather than an
explicit list. The fact \lstinline|localTy X A| records that \lstinline|X| has
type \lstinline|A|, and a variable is typed by the clause
\lstinline|infer X X A :- localTy X A|. Below a binder, the checker extends the
program temporarily with \lstinline|pi x\ localTy x A ==> Goal|: the fact is
available while \lstinline|Goal| is solved and is removed afterwards. Together,
\lstinline|pi| and \lstinline|==>| therefore correspond directly to extending the
context to $\Gamma, x : A$. Because the runtime manages this context along the
lexical structure of the computation, no context parameter has to be threaded
through the typing rules.

\subsection{Defining the language in HOAS}
In this section we present how we modelled our dependently type language within Elpi, with the whole definition shown in \cref{lst:elpi-syntax}.
\begin{lstlisting}[language=Elpi, caption={The syntax of the language written in Elpi},
label={lst:elpi-syntax}]
kind tm type.
type set  tm.
type eq   tm -> tm -> tm.
type refl tm -> tm.
type app  tm -> tm -> tm.
type lam  (tm -> tm) -> tm.
type arr  tm -> (tm -> tm) -> tm.
type ann  tm -> tm -> tm.
type hole tm.
\end{lstlisting}

The constructor \lstinline|set| is the universe of types, for which we use the
simplified rule \lstinline|set : set|. Only \lstinline|lam| and \lstinline|arr|
contain meta-level functions: $\lambda x.t$ is represented as
\lstinline|lam (x\ T)| and $(x : A) \to B$ as \lstinline|arr A (x\ B)|. There is
no constructor for bound variables. Occurrences of \lstinline|x| are Elpi
variables bound by the meta-level abstraction, so object-level
$\alpha$-equivalence is meta-level $\alpha$-equivalence. The remaining
constructors are first-order: \lstinline|ann T A| annotates a term with a type,
\lstinline|eq L R| is the equality type, \lstinline|refl| is checked against an
equality whose sides are definitionally equal, and \lstinline|hole| is a
placeholder that is elaborated to a unification variable. As an example, the polymorphic identity function $\lambda A.\lambda x.x :: (A : \mathsf{Set}) \to (x : A) \to A$ is written as follows:

\begin{lstlisting}[language=Elpi, caption={The polymorphic identity function in HOAS},
label={lst:elpi-identity}]
ann (lam (A\ lam (x\ x))) (arr set (A\ arr A (x\ A)))
\end{lstlisting}

\subsubsection{Bidirectional type checking}

Lambda abstractions and reflexivity are checked against an expected type,
whereas applications and annotated terms are inferred.
\Cref{lst:elpi-rules} shows the rules for dependent function types, lambda
abstractions, and application.

\begin{lstlisting}[language=Elpi, caption={Typing rules for binders and application},
label={lst:elpi-rules}]
infer (arr A B) (arr A1 B1) set :-
  check A set A1,
  pi x\ localTy x A1 ==> check (B x) set (B1 x).

check (lam F) Expected (lam G) :-
  whnf Expected (arr A B),
  pi x\ localTy x A ==> check (F x) (B x) (G x).

infer (app F X) (app F1 X1) Result :-
  infer F F1 FunctionType,
  whnf FunctionType (arr A B),
  check X A X1,
  Result = B X1.
\end{lstlisting}

Applying the meta-level function \lstinline|B| to the fresh eigenvariable
\lstinline|x| opens the object-language binder, and because \lstinline|x| is
passed explicitly to \lstinline|B1|, the elaborated codomain may depend on it.
The lambda rule follows the declarative rule closely: the expected type is
reduced to a function type, \lstinline|x| is assigned the domain \lstinline|A|
by a hypothetical clause, and the body \lstinline|F x| is checked against
\lstinline|B x|. No freshness side condition is needed, since the eigenvariable
is fresh by construction and scoped to the recursive call. In the application
rule, \lstinline|Result = B X1| substitutes the argument into the codomain by
meta-level application, where the scope graph implementation needs an explicit
substitution operation.

\subsubsection{Substitution and normalisation}

The advantage of HOAS is clearest in $\beta$-reduction. Since \lstinline|app|
admits $\beta$-redexes, we still need weak head normalisation:

\begin{lstlisting}[language=Elpi, caption={Beta reduction through meta-level application},
label={lst:elpi-beta}]
whnf (app F X) R :-
  whnf F F1,
  whnf-app F1 X R.
whnf T T.

whnf-app (lam Body) X R :-
  whnf (Body X) R.
whnf-app F X (app F X).
\end{lstlisting}

\noindent In \texttt{whnf-app}, \lstinline|Body X| substitutes \lstinline|X|
for the variable bound by \lstinline|Body|. The runtime performs this through
meta-level $\beta$-reduction, which is capture-avoiding without an explicit
traversal or freshening of the object-language term. For example,
\lstinline|app (lam (x\ x)) set| reduces via \lstinline|(x\ x) set| to
\lstinline|set|. Scope graphs, in contrast, keep binders and references as
first-order syntax. They determine which declaration an occurrence denotes, but
do not perform substitution, so our Statix implementation must define it
explicitly, preserve the binding relationships of the substituted term, and
avoid capture when a term moves below a binder (\cref{sec:substitution}).

Elpi's $\beta$-reduction is very useful in type checking equality. The rule for \lstinline|eq L R| infers the type of \lstinline|L| and checks \lstinline|R| against it, and \lstinline|refl T| has the inferred type \lstinline|eq T1 T1|. Unifying this type with an expected equality forces both sides to unify with the same term, possibly after normalisation, so \lstinline|refl| succeeds whenever the two sides are definitionally equal. For instance, \lstinline|refl x| checks against $(\lambda y.y)\;x \equiv x$ because conversion reduces the left-hand side to \lstinline|x|.

\subsubsection{Holes and scoped metavariables}

A \lstinline|hole| is elaborated to an Elpi unification variable that records
the eigenvariables in scope where it occurs. Checking
\lstinline|lam (A\ lam (x\ hole))| against
\lstinline|arr set (A\ arr A (x\ A))| elaborates the hole to a metavariable that
occurs as \lstinline|M A x|. Its solution may be \lstinline|x|, a term depending
only on \lstinline|A|, or a closed term, provided it has the expected type.
Elpi exposes this context through built-ins: \lstinline|names L| returns the
eigenvariables in scope, and \lstinline|prune V L| unifies \lstinline|V| with a
unification variable that sees only the names in \lstinline|L|. With these two
primitives, object-language holes become Elpi metavariables directly. Elpi's
higher-order unification then performs the pattern checks and delays
constraints outside the pattern fragment, all of which our Statix
implementation has to provide itself (\cref{sec:Inference}).

\subsection{HOAS as an alternative to scope graphs}

The HOAS implementation delegates much of the work of manipulating binders to
the meta-language, but the context managed by \lstinline|pi| and hypothetical
clauses is lexical and stack-structured (a hypothetical declaration exists only
while its subgoal is being solved). This matches lambda abstractions and
dependent function types, where a variable is visible only in the body. Module
systems, however, create visibility between parts of the program that are not
related in the syntax tree. In \cref{lst:moduleresolution}, the declaration of
\lstinline|x| in module \lstinline|B| is not a lexical ancestor of its use in
\lstinline|A|. In the scope graph (\cref{fig:scopegrahimport}), resolving
\lstinline|x| follows the import edge from $s_A$ to $s_B$, and that edge serves
every reference in \lstinline|A|. A purely HOAS implementation cannot obtain
this by opening an object-language binder, because the declaration and its use
lie in different branches of the tree and visibility is created by the
\lstinline|open| statement rather than by nesting. The implementation must
instead locate the module, retrieve its exported declarations, and make them
available while checking the rest of the body, with additional policies for
shadowing and qualified access. Such an encoding is possible in Elpi, for
example through an explicit environment or relations describing modules and
their exports, but it gives up the simplicity of the hypothetical context: name
resolution becomes a separate user-defined mechanism layered on top of HOAS.


\section{\label{sec:related-work}Related work}

In this section, we compare our approach with existing work in the domain of dependent type elaboration, higher-order unification, and declarative name binding.

\subsection{Higher-order unification and elaboration}
In Miller's pattern fragment, metavariables are applied only to distinct bound
variables. Unification within this fragment is decidable and has most general
unifiers \autocite{miller_logic_1991}. Mazzoli
and Abel formulate dependent type checking as the generation and solution of
unification constraints \autocite{mazzoli2016typechecking}. The elaborator of
Lean uses unification to reconstruct implicit arguments and other omitted
information \autocite{demoura2015elaboration}, and Agda takes a similar approach
\autocite{norell2007practical}. Abel and Pientka go beyond the static fragment
with dynamic pattern unification, which postpones constraints outside the
fragment until other solutions bring them back into it, and with pruning,
which removes dependencies that would otherwise block a solution
\autocite{abel_extensions_2018}. Our Statix implementation solves only
constraints that are already patterns and implements neither postponement nor
pruning.

\subsection{Scope graphs and dependent typing in Statix}
Neron et al.\ introduced scope graphs as a language-independent model of name
resolution \autocite{neron_extensible_2015}. Statix combines scope graph
construction and queries with typing constraints in one declarative
specification language \autocite{van_antwerpen_scopes_2018,
4bf44aa1779c4a968c555e1b54e16119}. Brouwer specified a dependently typed
language in Statix, with type-level computation through substitutions stored in
the scope graph, but without higher-order unification
\autocite{none_dependently_2023}. Our language follows that design and adds
metavariables, a separate metavariable scope, and higher-order pattern
unification.

\subsection{Contextual metavariables}
Presentations of higher-order unification usually record the context of a
metavariable in the unification problem itself, for example as the contextual
type of a metavariable in contextual modal type theory
\autocite{nanevski2008contextual}. Our implementation does not store this
context separately. It recovers it by querying the scope graph for the binders
visible from the scope in which the metavariable was created.

\subsection{HOAS and logic programming}
In HOAS, object-language binders are represented by meta-language binders
\autocite{pfenning_higher-order_nodate}. Elpi is a $\lambda$Prolog dialect for
$\lambda$-tree syntax with built-in higher-order pattern unification and
suspension of constraints outside the fragment \autocite{dunchev_elpi_2015}. We
use it in \cref{sec:ScopeGraphs} as the point of comparison for our Statix
implementation.

\section{\label{sec:conclusion}Conclusion}

With respect to RQ1, our Statix implementation shows that scope graphs can
provide the binding information required by higher-order pattern unification:
the variables a solution may use are obtained from the scope graph and used to
construct well-scoped higher-order solutions. Metavariables additionally need
state that is visible independently of the lexical scope in which a solution is
found, which led to the separate metavariable scope of \cref{sec:Inference}.
With respect to RQ2, the comparison with Elpi shows that HOAS delegates lexical
binding, capture-avoiding substitution, and higher-order unification to the
meta-language, whereas scope graphs make these operations explicit but directly
support non-lexical name resolution, including modules, qualified references,
and forward references. Overall, higher-order pattern unification is compatible
with scope-graph-based name binding. The main remaining limitations stem from
the solver behaviour that a more complete elaborator requires, not from scope
graphs themselves.

\subsection{Future Work}
\label{sec:future-work}

\paragraph{Constraint postponement and reactivation.}
The most immediate limitation is the absence of constraint postponement. A
constraint outside the pattern fragment may become a pattern problem after later
instantiations, so it should be suspended and reactivated when one of its
metavariables is solved, rather than rejected eagerly.

\paragraph{Pruning.}
A proposed solution may mention a variable outside the metavariable's context
only because that variable is an argument to another metavariable. Pruning that
other metavariable's context removes the offending dependency and would let the
solver handle more higher-order constraints.

\paragraph{Closer integration with the Statix solver.}
Metavariable state is currently passed explicitly through a separate chain of
scopes, because scope-graph bindings are immutable and the state of Statix
unification variables cannot be inspected. Letting Statix unification variables
depend on a local context, or exposing their state, could remove much of this
explicit state management.

\section*{Data-Availability Statement}
The Statix specification of the dependently typed language (an Eclipse/Spoofax
project with the examples and tests used during development) and the Elpi
implementation used in \cref{sec:ScopeGraphs} are available at
\url{https://github.com/tdrAndrei/master_thesis/releases/tag/v1.0.0}.

\begin{acks}
Generative AI tools were used for wording, for formatting figures and some LaTeX code, for finding documentation and related papers, and for finding Elpi built-in functions that apply multiple arguments to a metavariable. They were not used to develop the metavariable scoping theory or the Statix code, and all technical claims were verified against the cited literature.
\end{acks}

\printbibliography{}

\clearpage
\appendix
\section{Reduction rules}
\label{app:reduction}

This appendix gives the complete reduction rules of the Statix type checker
summarised in \cref{sec:beta-reduction}.

\subsection{Weak head normalisation}

Weak head normalisation is implemented as a head-reduction procedure with an
explicit argument spine. We write
\[
\mathsf{whnf}_h(s; e; \overline{a}) = (s', e')
\]
to mean that expression \(e\), evaluated in scope \(s\), reduces to weak head
normal form \(e'\) under scope \(s'\), while carrying a pending argument spine
\(\overline{a}\). Each argument in the spine is a closure \((s_i,e_i)\), where
\(s_i\) is the scope in which the argument \(e_i\) must be interpreted. The
ordinary weak head normalisation function is the special case with an empty
argument spine, \(\mathsf{whnf}(s;e) = \mathsf{whnf}_h(s;e;\epsilon)\).
\Cref{fig:whnf} gives the rules.

\begin{figure}[tbp]
\[
\begin{array}{rcll}
\mathsf{whnf}_h(s; e_1\ e_2; \overline{a})
&=&
\mathsf{whnf}_h(s; e_1; (s,e_2) :: \overline{a})
& \textsc{Wh-App}
\\[0.8em]

\mathsf{whnf}_h(s; (e : A); \overline{a})
&=&
\mathsf{whnf}_h(s; e; \overline{a})
& \textsc{Wh-Ann}
\\[0.8em]

\mathsf{whnf}_h(s; \mathbf{let}\ x = v\ \mathbf{in}\ b; \overline{a})
&=&
\mathsf{whnf}_h(s[x' \mapsto (s,v)]; b; \overline{a})
& \textsc{Wh-Let}
\\
&&
\multicolumn{2}{l}{\text{where } x' = \mathsf{fresh}(s,x)}
\\[0.8em]

\mathsf{whnf}_h(s; \lambda x.\ b; (s_a,a) :: \overline{a})
&=&
\mathsf{whnf}_h(s[x' \mapsto (s_a,a)]; b; \overline{a})
& \textsc{Wh-Beta}
\\
&&
\multicolumn{2}{l}{\text{where } x' = \mathsf{fresh}(s,x)}
\\[0.8em]

\mathsf{whnf}_h(s; \lambda x.\ b; \epsilon)
&=&
(s,\lambda x.\ b)
& \textsc{Wh-Lam}
\\[0.8em]

\mathsf{whnf}_h(s; H; \overline{a})
&=&
\mathsf{rebuild}((s,H), \overline{a})
& \textsc{Wh-Head}
\\
&&
\multicolumn{2}{l}{
H \in
\{
\Pi x : A.\ B,\ A \to B,\ \mathsf{Set}
\}}
\\[0.8em]

\mathsf{whnf}_h(s; x; \overline{a})
&=&
\mathsf{whnf}_h(s_v; v; \overline{a})
& \textsc{Wh-VarSubst}
\\
&&
\multicolumn{2}{l}{
\text{if } \mathsf{lookupSubst}(s,x) = (s_v,v)}
\\[0.8em]

\mathsf{whnf}_h(s; x; \overline{a})
&=&
\mathsf{rebuild}((s,x), \overline{a})
& \textsc{Wh-VarStuck}
\\
&&
\multicolumn{2}{l}{
\text{if } \mathsf{lookupSubst}(s,x) \text{ is undefined}}
\end{array}
\]
\caption{Weak head normalisation with an explicit argument spine.}
\label{fig:whnf}
\Description{Eight equations defining whnf_h: Wh-App, Wh-Ann, Wh-Let and Wh-Beta perform head computation, Wh-Lam leaves a lambda without pending arguments unchanged, and Wh-Head, Wh-VarSubst and Wh-VarStuck handle stuck heads and variables with or without a delayed substitution.}
\end{figure}

The first four rules perform head computation. Applications are decomposed into
a head and an explicit argument spine. Type annotations are ignored during
reduction. Let-bindings extend the current scope with a delayed substitution,
and lambda abstractions consume one pending argument by extending the current
scope with a delayed substitution for the bound variable. If a lambda has no
pending argument, it is already in weak head normal form.

The remaining rules describe stuck heads. A \(\Pi\)-type and \(\mathsf{Set}\)
do not reduce at the head position, so the pending spine is rebuilt. Variables
reduce only when they have a delayed substitution in the current scope.
Otherwise, they are neutral terms, and the spine is rebuilt around them.
\(\mathsf{rebuild}\) reconstructs applications once head reduction becomes
stuck:
\[
\begin{array}{rcl}
\mathsf{rebuild}((s,e), \epsilon)
&=&
(s,e)
\\[0.5em]
\mathsf{rebuild}((s,e), a :: \overline{a})
&=&
\mathsf{rebuild}(\mathsf{apply}((s,e),a),\overline{a}).
\end{array}
\]
Applying a head to an argument preserves the argument's original scope. If the
head and argument are already in the same scope, the application can be rebuilt
directly:
\[
\mathsf{apply}((s,e),(s,a)) = (s, \mathsf{App}(e, a)).
\]
If the argument comes from a different scope or we have made some progress
evaluating it, the argument is stored as a fresh temporary substitution, and the
rebuilt application refers to the temporary variable:
\[
\mathsf{apply}((s,e),(s_a,a))
=
(s[t \mapsto (s_a,a)],\ \mathsf{App}(e, t))
\qquad
\text{where } t = \mathsf{fresh}(\_, \_app).
\]

\subsection{Full normalisation}

Full normalisation first reduces the input expression to weak head normal form
and then, once the outermost constructor is known, recursively normalises its
immediate subexpressions. Unlike weak head normalisation, it continues under
lambda abstractions, inside applications, and inside function types. We write
\(\mathsf{normalise}(s,e) = e'\) to mean that expression \(e\), evaluated in
scope \(s\), fully normalises to \(e'\). The auxiliary judgment
\(\mathsf{normalise}_{\mathsf{wh}}(s,e) = e'\) normalises an expression that has
already been reduced to weak head normal form. \Cref{fig:normalisation} gives
the rules.

\begin{figure}[tbp]
  \begin{mathpar}
  \inferrule*[right=\textsc{Norm-Whnf}]
    {
      \mathsf{whnf}(s,e) = (s',w)
      \\
      \mathsf{normalise}_{\mathsf{wh}}(s',w) = n
    }
    {
      \mathsf{normalise}(s,e) = n
    }

  \and

  \inferrule*[right=\textsc{Norm-Pi}]
    {
      \mathsf{normalise}(s,A) = A'
      \\
      \mathsf{normalise}(s,B) = B'
    }
    {
      \mathsf{normalise}_{\mathsf{wh}}(s,\Pi x : A.\ B)
      =
      \Pi x : A'.\ B'
    }

  \and

  \inferrule*[right=\textsc{Norm-Lam}]
    {
      \mathsf{normalise}(s,b) = b'
    }
    {
      \mathsf{normalise}_{\mathsf{wh}}(s,\lambda x.\ b)
      =
      \lambda x.\ b'
    }

  \and

  \inferrule*[right=\textsc{Norm-App}]
    {
      \mathsf{normalise}(s,f) = f'
      \\
      \mathsf{normalise}(s,a) = a'
    }
    {
      \mathsf{normalise}_{\mathsf{wh}}(s,f\ a)
      =
      f'\ a'
    }

  \and

  \inferrule*[right=\textsc{Norm-Neutral}]
    { }
    {
      \mathsf{normalise}_{\mathsf{wh}}(s,e) = e
    }

  \end{mathpar}
  \caption{Full normalisation rules.}
  \label{fig:normalisation}
  \Description{Inference rules Norm-Whnf, Norm-Pi, Norm-Lam, Norm-App and Norm-Neutral, defining full normalisation of an expression in a scope via weak head normalisation followed by normalisation of the immediate subexpressions.}
\end{figure}

\end{document}